\documentclass[%
reprint,
floatfix,
superscriptaddress,
amsmath,amssymb,
aps,
prb,
]{revtex4-2}

\usepackage{subfigure}
\usepackage{bm}
\usepackage{dcolumn}
\usepackage{float}
\usepackage{multirow}
\usepackage{color,xcolor}
\usepackage{natbib}
\setcitestyle{super,open={},close={},citesep={,}}
\makeatletter
\def\place@bibnumber#1{#1.}
\makeatother
\usepackage{siunitx}

\usepackage{graphicx}

\usepackage{hyperref}
\hypersetup{hypertex=true,
	colorlinks=true,
	linkcolor=blue,
	anchorcolor=blue,
	citecolor=blue,
	urlcolor=blue}
\newcommand{\refdoi}[2]{\href{https://doi.org/#1}{#2}}

\begin{document}

\title{Discovering advanced spin functionalities through large-scale DFT-based effective magnetic models}
\author{Yingwei Chen}
\thanks{These authors contributed equally to this work.}
\affiliation{Key Laboratory of Computational Physical Sciences (Ministry of Education), Institute of Computational Physical Sciences, and Department of Physics, Fudan University, Shanghai 200433, China}
\affiliation{Research Laboratory for Quantum Materials, Department of Physics and Materials, The Hong Kong Polytechnic University, Hong Kong SAR, China}

\author{Liangliang Hong}
\thanks{These authors contributed equally to this work.}
\affiliation{Key Laboratory of Computational Physical Sciences (Ministry of Education), Institute of Computational Physical Sciences, and Department of Physics, Fudan University, Shanghai 200433, China}

\author{Hongyu Yu}
\affiliation{Key Laboratory of Computational Physical Sciences (Ministry of Education), Institute of Computational Physical Sciences, and Department of Physics, Fudan University, Shanghai 200433, China}

\author{Xiangang Wan}
\affiliation{National Laboratory of Solid State Microstructures and School of Physics, Nanjing University, Nanjing 210093, China}
\affiliation{Collaborative Innovation Center of Advanced Microstructures, Nanjing University, Nanjing 210093, China}
\affiliation{Jiangsu Physical Science Research Center, Nanjing University, Nanjing 210093, China}

\author{Hongjun Xiang}
\email{hxiang@fudan.edu.cn}
\affiliation{Key Laboratory of Computational Physical Sciences (Ministry of Education), Institute of Computational Physical Sciences, and Department of Physics, Fudan University, Shanghai 200433, China}

\author{Xingao Gong}
\affiliation{Key Laboratory of Computational Physical Sciences (Ministry of Education), Institute of Computational Physical Sciences, and Department of Physics, Fudan University, Shanghai 200433, China}

\date{December 19, 2026}
\begin{abstract}
Magnetic order, symmetry, and thermal stability govern the functionality of magnetic materials. Yet these properties remain poorly characterized for many synthesized compounds. Here we develop a high-throughput workflow that fits symmetry-constrained spin Hamiltonians to first-principles energies and spin forces. Using these models, we perform Monte Carlo searches across magnetic supercells and estimate ordering temperatures for 4462 materials. Magnetic symmetry analysis identifies 458 altermagnetic candidates, including 18 with calculated ordering temperatures at or above room temperature. Further screening in this temperature range yields candidates for ferromagnetic and ferrimagnetic nonmetals and for noncollinear order, as well as 67 magnetic topological candidates identified through spin--orbit-coupled band calculations. Representative predictions include ferromagnetic semiconducting behavior in NaMn$_3$F$_{10}$, nearly coplanar noncollinear order in the kagome metal ScCr$_6$Ge$_6$, and two Weyl points of opposite chirality near the Fermi level in ferromagnetic NiAsS. With calculated ordering temperatures above room temperature, these compounds provide specific targets for experimental tests of magnetic order and electronic structure.
\end{abstract}
\maketitle

\section{Introduction}\label{sec:introduction}

Magnetic materials are central to information storage, sensing, and spin-based technologies\cite{coey2010}. The magnetic ground state and its symmetry govern key electronic and spin properties, underpinning magnetic topology, altermagnetism, and unconventional spin excitations\cite{elcoro2021,xu2020,smejkal2022a,guo2023,chen2025magnons}. These functionalities also depend on temperature, because thermal fluctuations can destabilize the magnetic order that supports them. Discovering magnetic ground states and characterizing their thermal stability, particularly their ordering temperatures, are therefore essential to expanding the range of magnetic materials available for applications.

Several experimental techniques, including neutron diffraction and resonant magnetic x-ray scattering, can resolve ordered magnetic structures\cite{coey2010}. These techniques require suitable samples and specialized instruments. Resolving complex spin arrangements may also require complementary measurements and symmetry analysis\cite{perezmato2015,zhou2026}. Consequently, detailed magnetic structures have been established for only a small fraction of the synthesized compounds containing magnetic ions\cite{zagorac2019,magndata2016a,magndata2016b,zhou2026}. This disparity leaves many existing materials without the magnetic-structure information needed to assess their potential functionality. Computational prediction is thus an important complement to experiment, enabling systematic exploration of magnetic ground states.

Density functional theory (DFT) can compare the energies of candidate magnetic configurations. However, evaluating only a small number of spin configurations and magnetic periodicities may leave lower-energy magnetic orders unexplored. To make these searches tractable, symmetry-based methods use representation analysis, magnetic-space-group constraints, and cluster-multipole theory to construct compact candidate sets for DFT evaluation\cite{perezmato2015,bertaut1968,huebsch2021,nomoto2024}. Recent high-throughput studies have extended this strategy to magnetic-structure prediction and candidate screening using irreducible representations, spin space groups, and related symmetry criteria\cite{chen2024ssg,liu2026ossg,zhou2026,li2025symmetry,nomoto2026ossg,bose2026altermagnets}. Symmetry reduces the number of trial structures. Estimating how those structures respond to thermal fluctuations still requires a tractable energy model.

Effective magnetic models offer a practical way to describe temperature effects by expressing first-principles energetics in terms of interacting spins. Their parameters can be obtained by mapping first-principles energies onto a spin Hamiltonian or by calculating exchange interactions within linear-response theory\cite{liechtenstein1987,xiang2013,he2021tb2j,wang2023}. Machine-learning approaches have also been used to fit effective spin Hamiltonians with complex magnetic interactions to first-principles data\cite{li2020spin,yu2022}. Monte Carlo simulations of fitted spin Hamiltonians capture thermal spin fluctuations and estimate magnetic-ordering temperatures\cite{xiang2021}. For ground-state searches, Monte Carlo followed by local spin relaxation identifies low-energy configurations without requiring DFT evaluation of every candidate. These capabilities make effective-model approaches suitable for high-throughput magnetic ground-state searches across large material sets.

In this article, we use DFT-based effective magnetic models to predict magnetic structures, analyze their symmetries, and estimate ordering temperatures for 4462 retained materials. Combined with electronic-structure calculations, these results support screening for altermagnets, ferromagnetic and ferrimagnetic nonmetals, high-temperature noncollinear magnets, and magnetic topological candidates. The resulting candidates provide experimentally testable systems for investigating the predicted magnetic orders and their associated functional properties.

\section{Results}\label{sec:results}

\subsection{High-throughput magnetic ground-state searches}\label{sec:effective_models}

\begin{figure*}[t]
\centering
\includegraphics[width=\textwidth]{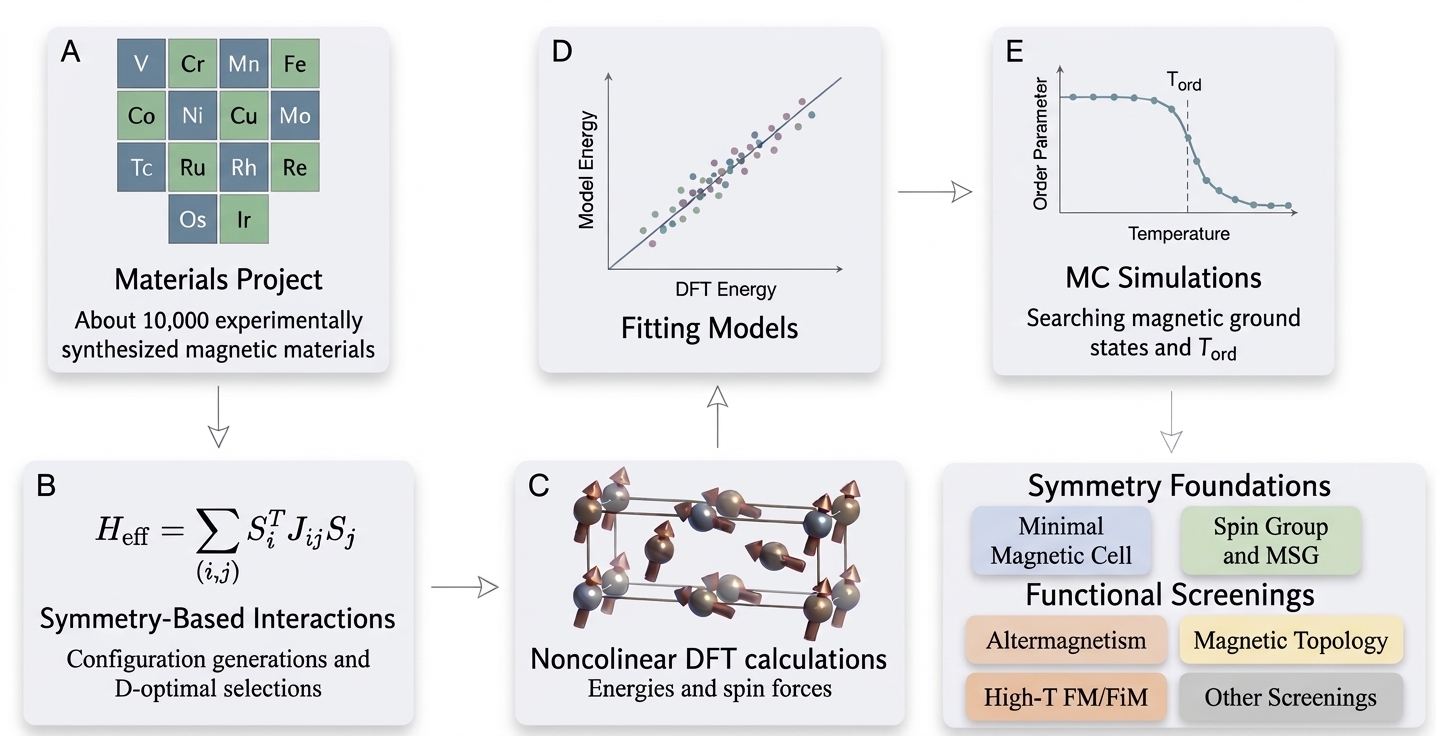}
\caption{High-throughput prediction of magnetic structures and ordering temperatures using DFT-based effective magnetic models. The entire diagram is schematic.}
\label{fig:workflow}
\end{figure*}

We establish a high-throughput workflow for magnetic-structure prediction and ordering-temperature estimation, as shown in Fig.~\ref{fig:workflow}. From the Materials Project\cite{jain2013}, we select 9,773 entries with evidence of experimental synthesis. For each structure, we use the Property Analysis and Simulation Package for materials (PASP)\cite{lou2021pasp} to identify the symmetry-allowed terms in the bilinear spin Hamiltonian
\begin{equation}\label{eq:effective_hamiltonian}
H_{\mathrm{eff}}=\sum_{(i,j)}
\mathbf{S}_i^{\mathsf T}\mathsf{J}_{ij}\mathbf{S}_j.
\end{equation}
Here, $H_{\mathrm{eff}}$ is the effective magnetic energy, $i$ and $j$ label magnetic sites, $\mathbf{S}_i$ and $\mathbf{S}_j$ are normalized classical spin vectors, and $\mathsf{J}_{ij}$ is the interaction matrix. The sum includes intersite pairs ($i\ne j$) within a prescribed cutoff distance, for which $\mathsf{J}_{ij}$ describes isotropic exchange, antisymmetric Dzyaloshinskii--Moriya interactions, and symmetric anisotropic exchange. The on-site terms ($i=j$) describe quadratic single-ion anisotropy through the symmetric matrices $\mathsf{J}_{ii}$.

D-optimal sampling\cite{fedorov1972} selects an informative subset of spin configurations for fitting the spin Hamiltonian. For these configurations, noncollinear DFT calculations in the Vienna Ab initio Simulation Package (VASP)\cite{kresse1996,kresse1999} yield energies and spin forces, with the latter obtained from constraining fields\cite{zhang2026sld,brannvall2026}. We fit the symmetry-allowed parameters jointly to the energies and spin forces\cite{li2020spin}. We quantify the agreement with DFT using the energy and spin-force root-mean-square errors for the configurations used in fitting.

Using the fitted Hamiltonian, we perform parallel-tempering Monte Carlo (PTMC)\cite{hukushima1996} searches in symmetry-inequivalent supercells containing four, five, or six crystallographic primitive cells\cite{hart2008}. After local spin relaxation, we select the configuration with the lowest energy per primitive cell. We use the same Hamiltonian in finite-temperature Monte Carlo simulations with approximately 1,000 magnetic sites to estimate the ordering temperature $T_{\mathrm{ord}}$. The selected spin configuration is reduced to its minimal magnetic cell to determine its spin group and magnetic space group\cite{chen2024ssg,shinohara2023}.

After excluding entries with consistently near-zero DFT local moments and other unsuccessful calculations, we obtained low-energy magnetic structures and ordering-temperature estimates for 4462 of 9773 materials. Section~S2 of the Supplemental Material summarizes the reasons for these exclusions.

The median fitted energy root-mean-square error (RMSE) is 0.577~meV/atom, and 57.62\% of the retained models have a fitted energy RMSE of at most 1~meV/atom. Noncollinear states and conventional antiferromagnets account for 1589 and 1554 of the retained materials, respectively. The remaining entries comprise 604 ferromagnets, 458 altermagnetic candidates, and 257 ferrimagnets. Figure~S1 of the Supplemental Material shows the error distributions and magnetic-state fractions. The magnetic symmetry analysis and calculated ordering temperatures guide the searches presented below for altermagnets, ferromagnetic and ferrimagnetic nonmetals, high-temperature noncollinear magnets, and magnetic topological materials.

\subsection{High-temperature altermagnetic candidates}\label{sec:high_temperature_altermagnets}

Altermagnets exhibit momentum-dependent spin splitting in a magnetically compensated state, a combination of interest for spin transport\cite{smejkal2022a}. Identifying compounds that sustain altermagnetic order at or above room temperature is therefore an important goal. Of the 458 altermagnetic candidates identified in our search, 18 have calculated ordering temperatures $T_{\mathrm{ord}}\geq300$~K. For hematite ($\alpha$-Fe$_2$O$_3$), the model reproduces the altermagnetic classification and places the transition above 300~K. For seven other entries, the predicted magnetic state or ordering temperature is inconsistent with available experimental reports. The Supplemental Material compares these eight entries with experiment. Table~\ref{tab:high_temperature_altermagnets} lists eight candidates for which we found no experimental reports of the predicted magnetic structures.

\begin{table}[t]
\caption{Potential high-temperature altermagnetic candidates. MP ID denotes the Materials Project identifier, and SG is the input crystal space group. $T_{\mathrm{ord}}$ is the model ordering temperature; RMSE is the fitted energy root-mean-square error per atom.}
\label{tab:high_temperature_altermagnets}
\centering
\small
\setlength{\tabcolsep}{2pt}
\renewcommand{\arraystretch}{1.25}
\begin{tabular}{@{}l l c r r@{}}
\hline\hline
\noalign{\vskip 3pt}
Compound & MP ID & SG & \shortstack{$T_{\mathrm{ord}}$\\[2pt](K)} & \shortstack{RMSE\\[2pt](meV/atom)} \\
\noalign{\vskip 3pt}
\hline
FeSe$_2$ & mp-760 & $Pnnm$ & 590 & 7.885 \\
MnAlPt & mp-10892 & $P6_3/mmc$ & 491 & 2.645 \\
La$_3$AlVS$_7$ & mp-867967 & $P6_3$ & 428 & 0.794 \\
GaFe$_2$AgTe$_4$ & mp-1079848 & $I\bar{4}2m$ & 374 & 1.207 \\
Ce$_3$MnAlS$_7$ & mp-866500 & $P6_3$ & 338 & 0.907 \\
Pr$_3$MnGaS$_7$ & mp-1191521 & $P6_3$ & 320 & 0.735 \\
Nd$_3$MnAlS$_7$ & mp-864652 & $P6_3$ & 310 & 0.683 \\
Nd$_3$MnGaS$_7$ & mp-1190807 & $P6_3$ & 301 & 1.180 \\
\hline\hline
\end{tabular}
\end{table}

\begin{figure}[t]
\centering
\includegraphics[width=\columnwidth]{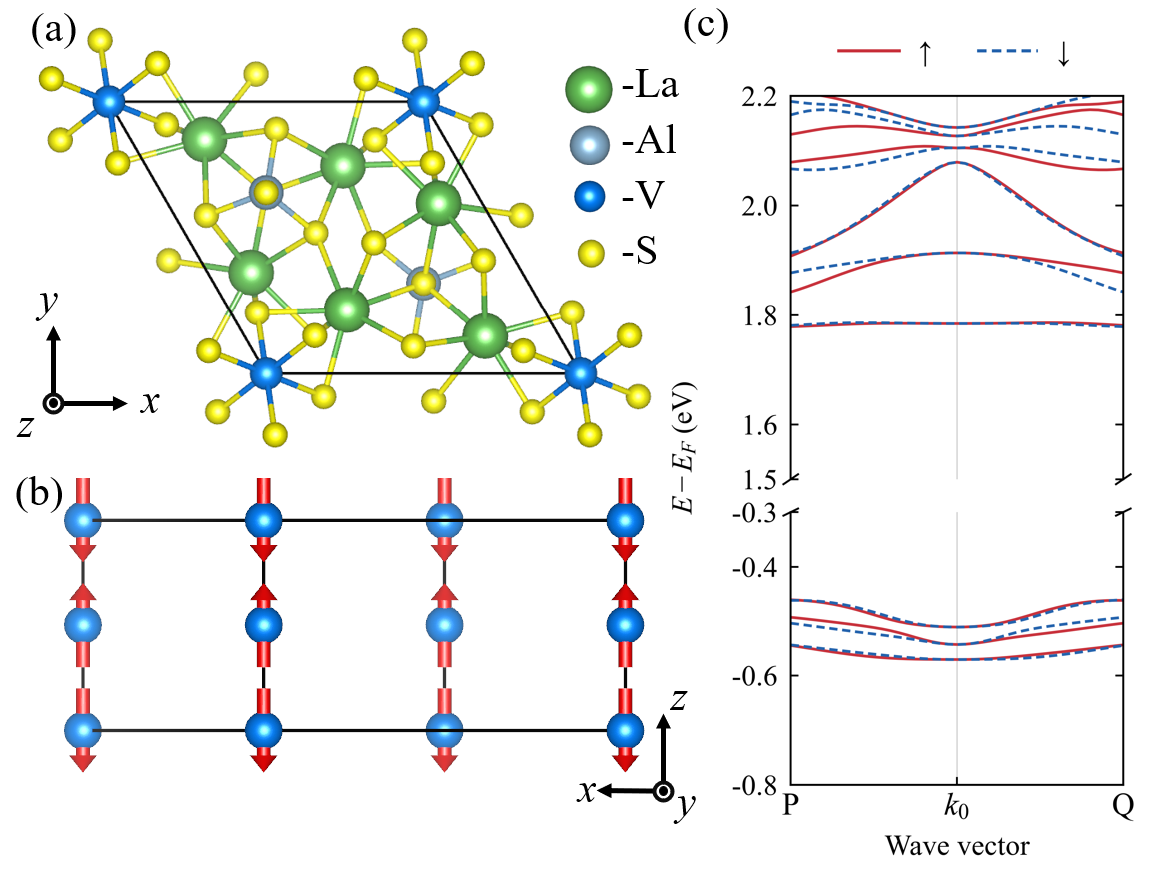}
\caption{La$_3$AlVS$_7$: (a) crystal structure, (b) compensated V moments, and (c) bands without spin--orbit coupling, referenced to the Fermi energy $E_F$. The red solid and blue dashed lines denote opposite spins. In fractional reciprocal coordinates, $P=(0.173,0.287,0.25)$ and $Q=(-0.173,-0.287,0.25)$ are related by a $180^\circ$ rotation about $z$, and $k_0=(0,0,0.25)$. The omitted energy interval contains no bands along the plotted path.}
\label{fig:la3alvs7}
\end{figure}

Earlier theoretical studies predicted altermagnetic states in MnAlPt, FeSe$_2$, and GaFe$_2$AgTe$_4$\cite{zhou2026,nomoto2024}. Here we focus on La$_3$AlVS$_7$ as a representative candidate for experimental investigation. Its crystal structure features chains of V ions along the $c$ axis, as shown in Fig.~\ref{fig:la3alvs7}(a). The fitted spin Hamiltonian retains three terms,
\begin{equation}
\begin{aligned}
H_{\mathrm{eff}}={}&K\sum_i(S_i^z)^2\\
&+\sum_{\langle i,j\rangle}\bigl[J_zS_i^zS_j^z
+J_\perp(S_i^xS_j^x+S_i^yS_j^y)\bigr],
\end{aligned}
\end{equation}
where $\langle i,j\rangle$ denotes nearest-neighbor V pairs along the chains, separated by 2.99~\AA. The fitted parameters are $K=-32.99$, $J_z=78.58$, and $J_\perp=108.33$~meV. The exchange favors antiparallel alignment along each chain, and the single-ion anisotropy favors the $c$-axis moment orientation shown in Fig.~\ref{fig:la3alvs7}(b). For this altermagnetic arrangement, the bands calculated without spin--orbit coupling in Fig.~\ref{fig:la3alvs7}(c) exhibit spin splitting, with opposite-spin branches interchanged between $P$ and $Q$.

The strong intrachain exchange gives a characteristic temperature scale of 428~K in the Monte Carlo simulations. The related sulfides Ce$_3$MnAlS$_7$, Pr$_3$MnGaS$_7$, Nd$_3$MnAlS$_7$, and Nd$_3$MnGaS$_7$ have calculated ordering temperatures near room temperature and form a series for studying compositional effects on magnetic order.

Metallic altermagnets are of interest for spintronics because their spin-dependent conductivity can enable electrical spin-current generation and magnetoresistive readout\cite{smejkal2022a}. MnAlPt (mp-10892) is one such candidate, as shown in Table~\ref{tab:high_temperature_altermagnets}. We also identify Ca$_5$MnPb$_3$ (mp-680842), Al$_6$Fe (mp-570001), ScCoSn (mp-1102101), and KMnCl (mp-1077452) as candidates for metallic altermagnetism. Their calculated ordering temperatures span 157--202~K, a range that includes the measured N\'eel temperature of 168~K for the well-studied metallic altermagnet CoNb$_4$Se$_8$\cite{regmi2025conbse,devita2026conbse}.

\subsection{High-temperature ferromagnetic and ferrimagnetic nonmetallic candidates}\label{sec:high_temperature_nonmetallic_magnets}

Ferromagnetic semiconductors that remain ordered above room temperature are scarce and are of interest for spin injection and spin filtering\cite{dietl2014ferromagnetic,moodera2007spinfilter}. We identify 11 candidates with predicted ferromagnetic or ferrimagnetic order, positive band gaps in the Materials Project, and calculated ordering temperatures $T_{\mathrm{ord}}\geq300$~K. Published measurements support the predicted magnetic order in four cases and indicate different magnetic behavior in three. The magnetic order of the screened phase remains experimentally unresolved in the other four cases, as summarized in Table~S4 of the Supplemental Material.

\begin{figure}[t]
\centering
\includegraphics[width=\columnwidth]{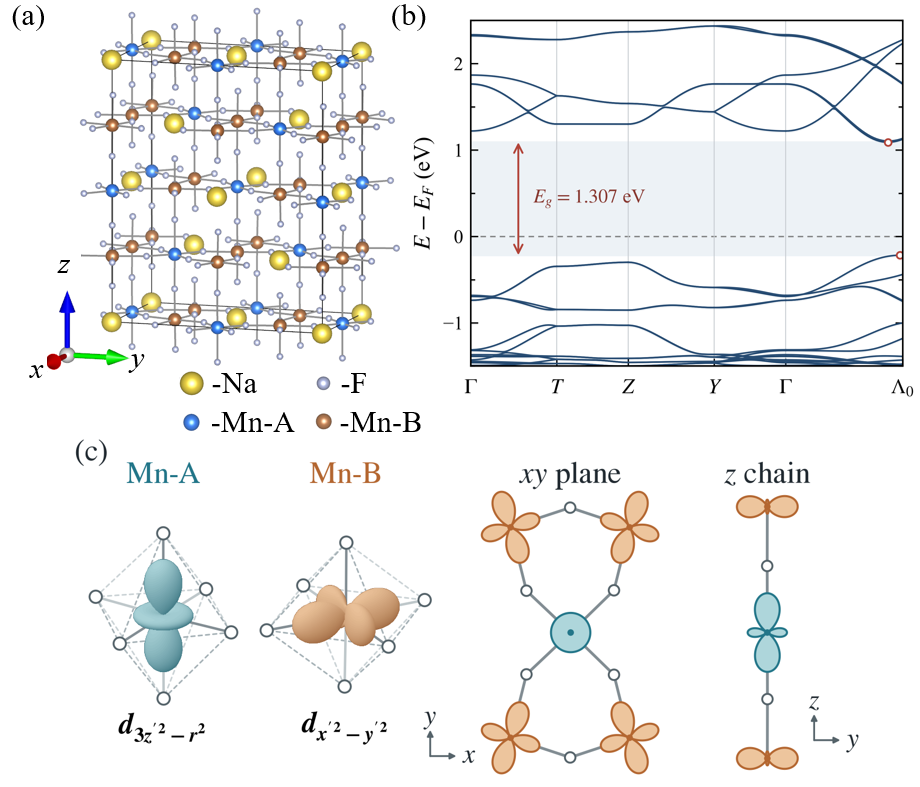}
\caption{(a) $Fdd2$ structure of NaMn$_3$F$_{10}$. (b) Electronic bands of the ferromagnetic state calculated with spin--orbit coupling and $U^{\mathrm{Mn}}=3.90$~eV, referenced to the Fermi energy $E_F$. The shaded region marks the 1.307~eV gap along the sampled path. (c) Schematic of the most occupied majority-spin $e_g$ orbitals at Mn-A and Mn-B and their orientations in the $xy$ plane and along the chain, based on DFT orbital occupations.}
\label{fig:namn3f10}
\end{figure}

Among the four candidates with unresolved magnetic order, NaMn$_3$F$_{10}$ (mp-541104) has a predicted ferromagnetic ordering temperature of 464~K. In the orthorhombic $Fdd2$ structure shown in Fig.~\ref{fig:namn3f10}(a), the predicted Mn moments align along $y$. Further DFT calculations at several Hubbard $U$ values consistently identify the ferromagnetic state as the lowest in energy among the configurations tested. The fitted model retains 15 pair-interaction coefficients and has a fitted energy RMSE of 0.924~meV/atom. For the four shortest Mn--Mn shells (3.68--3.90~\AA), all diagonal exchange coefficients are negative. In particular, the $J_{yy}$ components favor parallel alignment of the Mn moments along $y$ both within the chains and between chains.

The alternating orbital polarizations of the two inequivalent Mn sites, shown in Fig.~\ref{fig:namn3f10}(c), help explain the ferromagnetic intrachain exchange. At Mn-A, the more highly occupied majority-spin $e_g$ orbital has predominantly $d_{3z'^2-r^2}$ character and points along the nearly straight Mn--F--Mn chain. At Mn-B, the corresponding orbital has predominantly $d_{x'^2-y'^2}$ character and lies mainly in the $xy$ plane. This alternation is consistent with a ferromagnetic contribution from F-mediated superexchange along the chain\cite{kanamori1959superexchange,hou2014ferromagnetism}.

The calculated bands of the ferromagnetic state show a gap of 1.31~eV along the sampled path in Fig.~\ref{fig:namn3f10}(b). These results identify NaMn$_3$F$_{10}$ as a candidate ferromagnetic semiconductor with a predicted Curie temperature above room temperature.

\subsection{High-temperature noncollinear candidates}\label{sec:high_temperature_noncollinear}

Experimentally established noncollinear magnets with ordering temperatures above room temperature remain relatively limited, motivating the exploration of a broader range of materials. We identified 31 candidates with predicted noncollinear order, calculated ordering temperatures $T_{\mathrm{ord}}\geq300$~K, and fitted energy RMSEs below 10~meV/atom. Table~S6 of the Supplemental Material compares these candidates with available literature. Among the candidates that await experimental verification, we highlight ScCr$_6$Ge$_6$, a kagome compound predicted to exhibit noncollinear order above room temperature.

\begin{figure}[!t]
\centering
\includegraphics[width=\columnwidth]{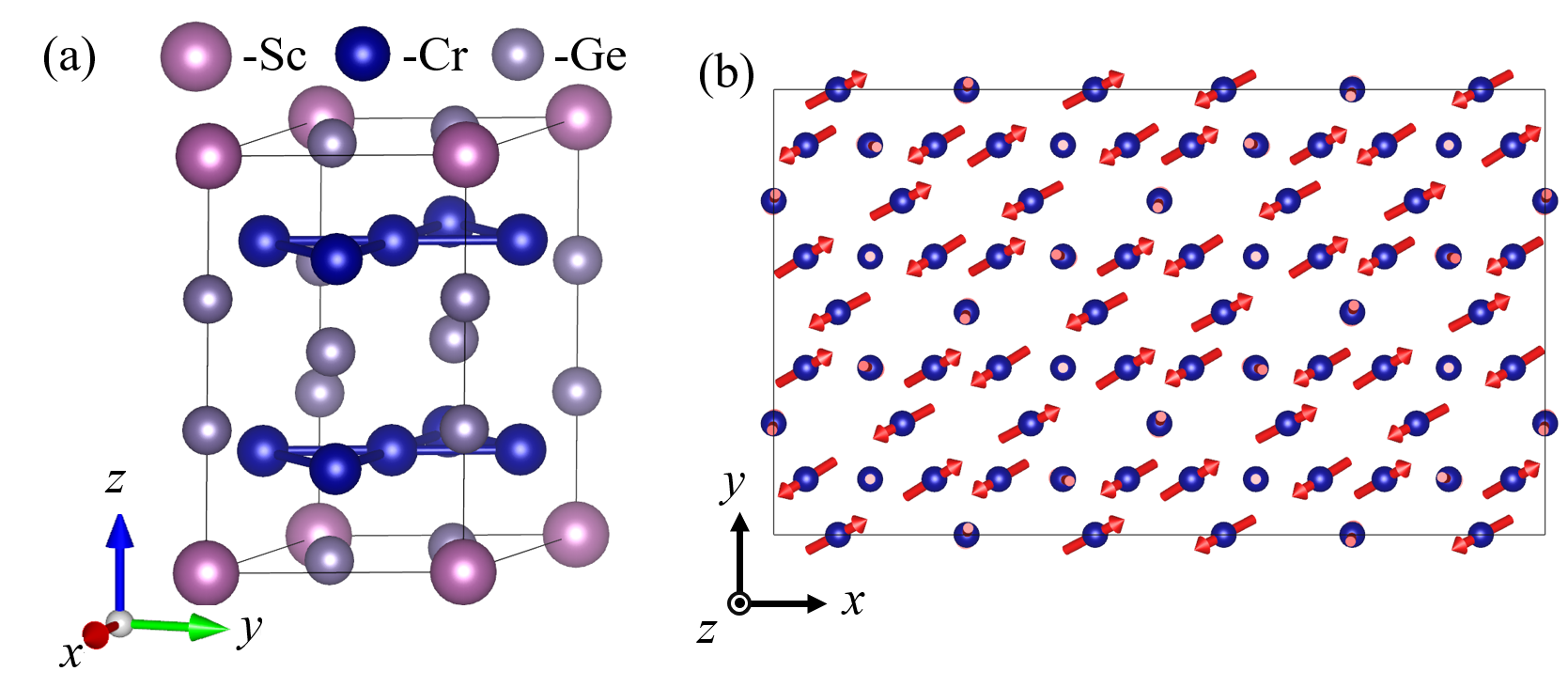}
\caption{Crystal and magnetic structures of ScCr$_6$Ge$_6$. (a) Crystallographic primitive cell. (b) Predicted noncollinear Cr-spin structure projected onto the Cartesian $xy$ plane; red arrows indicate spin directions. Sc and Ge are omitted in (b).}
\label{fig:sccr6ge6}
\end{figure}

ScCr$_6$Ge$_6$ crystallizes in the hexagonal space group $P6/mmm$, with Cr atoms forming the stacked kagome layers shown in Fig.~\ref{fig:sccr6ge6}(a). The predicted magnetic structure in Fig.~\ref{fig:sccr6ge6}(b) is nearly coplanar and nearly compensated, with a magnetic unit cell containing six crystallographic primitive cells. Nearest-neighbor Cr moments form angles of $117^\circ$--$126^\circ$, close to $120^\circ$. On a kagome triangle with three equivalent antiferromagnetic bonds, the $120^\circ$ arrangement minimizes the exchange energy by bringing the three spins to a zero vector sum. DFT calculations indicate that this magnetic state is metallic.

The fitted spin Hamiltonian includes an antiferromagnetic nearest-neighbor exchange $J_1$ within the kagome layers and two inequivalent ferromagnetic exchanges $J_2$ and $J_3$ between adjacent layers. Their isotropic components are $+108.5$, $-34.0$, and $-47.8$~meV, respectively. The strong intralayer exchange favors noncollinear correlations within the frustrated kagome network. The model also contains a 9.2-meV Dzyaloshinskii--Moriya term on a representative $J_1$ bond, about 8.5\% of the isotropic exchange on that bond. Together with symmetric exchange anisotropy, this term may help select the detailed noncollinear arrangement.

Monte Carlo simulations of the fitted spin Hamiltonian yield an ordering temperature of $T_{\mathrm{ord}}=488$~K. The corresponding thermal energy, $k_{\mathrm B}T_{\mathrm{ord}}\simeq42$~meV, is smaller than the dominant intralayer exchange $J_1$ and comparable to the magnitudes of the interlayer exchanges $J_2$ and $J_3$. These results identify ScCr$_6$Ge$_6$ as a candidate for experimental studies of noncollinear magnetic order above room temperature in a kagome metal.

\subsection{Magnetic topological candidates}\label{sec:magnetic_topological_candidates}

Magnetic topological materials can exhibit large anomalous Hall and Nernst responses associated with Berry curvature near band crossings\cite{liu2018anomaloushall,sakai2018anomalousnernst}. These effects motivate the search for topological materials that retain magnetic order above room temperature\cite{belopolski2019weyl}. We selected materials with calculated ordering temperatures $T_{\mathrm{ord}}\geq300$~K and computed spin--orbit-coupled bands for their predicted magnetic structures. We then analyzed the band symmetry characters using the Check Topological Magnetic Materials tool on the Bilbao Crystallographic Server\cite{elcoro2021,xu2020}. This screen identified 67 magnetic topological candidates.

The symmetry analysis assigns the 67 candidates to four classes based on band compatibility relations and elementary band representations. For 25 candidates, the occupied bands cannot be expressed as linear combinations of elementary band representations, even when disconnected parts of those representations are included. For ten candidates, the decomposition requires split elementary band representations. These two classes can indicate topological insulating band manifolds or semimetals. The remaining candidates comprise 31 enforced semimetals and one enforced semimetal with Fermi-level degeneracy. The Supplemental Material lists all 67 candidates and compares them with available experimental and theoretical reports.

Among the candidates with unresolved electronic topology, we focus on \mbox{NiAsS} (mp-3830). The fitted spin Hamiltonian predicts ferromagnetic order with Ni moments along $[111]$ and a Curie temperature of approximately 350~K. For comparison, Co$_3$Sn$_2$S$_2$, a well-studied ferromagnetic Weyl semimetal\cite{liu2019cosns}, has a measured Curie temperature of 177~K\cite{kassem2021cosns}. Short-range ferromagnetic Ni--Ni exchange dominates the fitted Hamiltonian, and the calculated bands for the predicted ferromagnetic state exhibit crossings near the Fermi level.

\begin{figure}[t]
\centering
\includegraphics[width=\columnwidth]{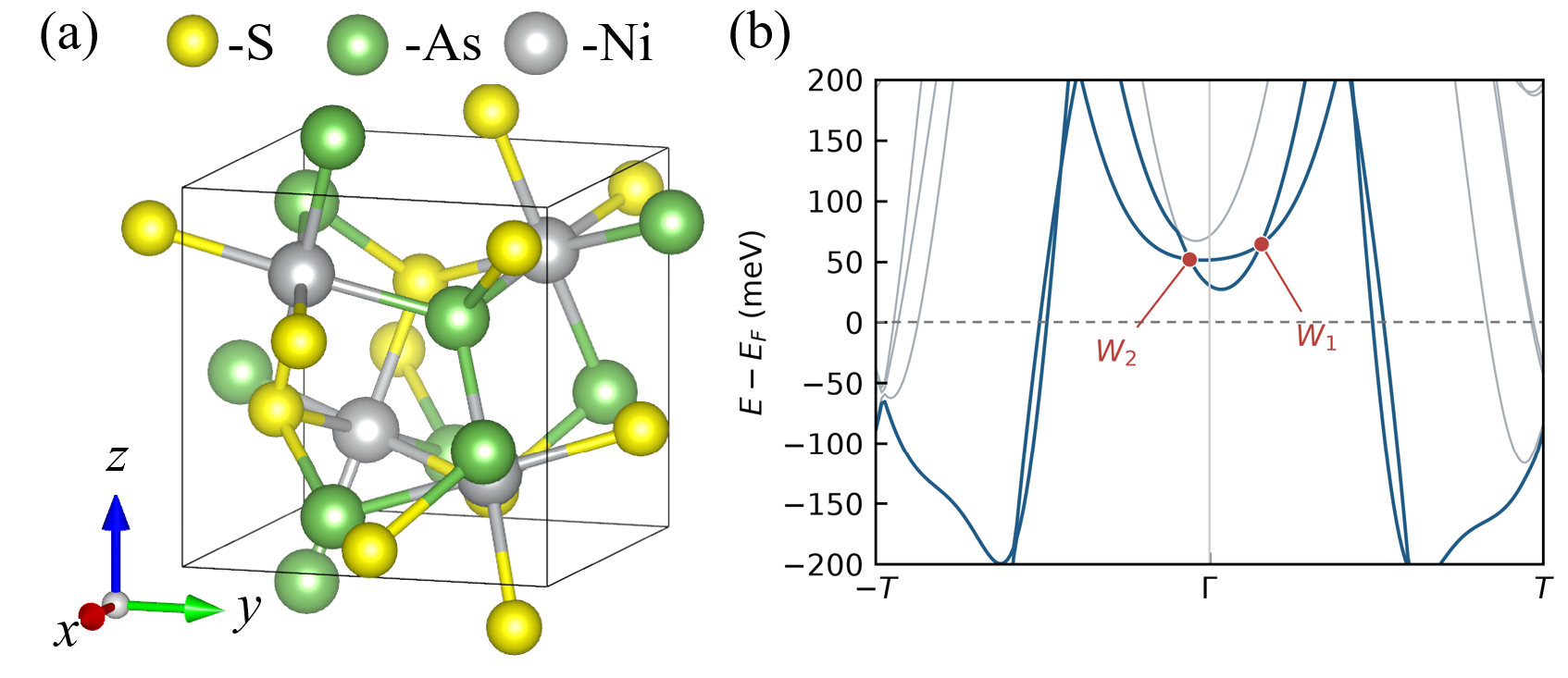}
\caption{Ferromagnetic NiAsS with Ni moments along $[111]$: (a) crystal structure and (b) spin--orbit-coupled Wannier bands relative to $E_F$. Red points mark the Weyl points $W_1$ and $W_2$.}
\label{fig:niass_weyl}
\end{figure}

A spinor Wannier Hamiltonian for the ferromagnetic configuration reproduces independent DFT bands near $E_F$. The interpolated bands are shown in Fig.~\mbox{\ref{fig:niass_weyl}}(b). Using WannierTools\cite{wu2018wanniertools}, we locate two Weyl points in this Hamiltonian, close to the $\Gamma$--$T$ line and its negative-$\mathbf{k}$ counterpart. Their fractional reciprocal coordinates are $\mathbf{k}_1\simeq(0.078,0.078,0.078)$ and $\mathbf{k}_2\simeq(-0.029,-0.029,-0.029)$, with calculated energies of 64.43 and 51.82~meV above $E_F$, respectively. Calculations on enclosing spheres yield chiral charges of $-1$ and $+1$, respectively. These results identify NiAsS as a possible magnetic Weyl semimetal.

\section{Discussion}\label{sec:discussion}

Our high-throughput workflow yielded magnetic-structure predictions and ordering-temperature estimates for 4462 retained materials, providing a basis for screening by magnetic symmetry and thermal stability. Together with electronic-structure calculations, this screening identified candidates for altermagnetism, nonmetallic ferromagnetism and ferrimagnetism, high-temperature noncollinear order, and magnetic band topology. La$_3$AlVS$_7$, NaMn$_3$F$_{10}$, ScCr$_6$Ge$_6$, and NiAsS provide representative targets for experimental follow-up across these four groups. The Supplemental Material also presents screens for ferromagnetic half-metals and symmetry-allowed linear magnetoelectric coupling.

The reliability of these assignments depends on the accuracy of the predicted magnetic structures. We therefore benchmarked our predictions against experimental data from MAGNDATA\cite{magndata2016a,magndata2016b}. Among 455 retained materials with comparable crystal structures, 281 agree at least in magnetic classification, including 123 with matching moment directions. We randomly selected 42 materials whose predicted spin arrangements did not match experiment for further direct DFT comparisons. These calculations favor the predicted order in 28 cases and the experimental order in 14. In nine of the latter cases, the energy difference is no larger than the corresponding material's fitted energy RMSE. In a separate check, the searches also recovered configurations matching the experimental spin arrangements for nine of the 14 materials, although the fitted model ranked them slightly above the selected states. Thus, disagreement with experiment can arise from the DFT description or from the model's ranking of competing orders. Material-specific electronic-structure treatments, targeted DFT comparisons, and, where needed, extensions of the spin model may address these different sources of uncertainty.

Close competition between magnetic orders may also offer a route to functional control. If small DFT energy differences persist after material-specific verification, strain\cite{lee2010strain}, pressure\cite{song2019pressure}, magnetic fields\cite{huang2017magnetism}, or carrier doping\cite{jiang2018doping} could stabilize an alternative order and make its predicted functionality accessible.

Although the predicted magnetic orders and ordering temperatures are subject to material-specific uncertainties, the screening provides a basis for prioritizing candidates for experimental follow-up. Combining high-throughput predictions with targeted measurements could uncover functional magnetic phases in already synthesized compounds whose magnetic order remains uncharacterized.

\section{Methods}\label{sec:methods}

\subsection{Materials and DFT calculations}

We selected Materials Project structures based on experimental provenance, cell size, and the presence of selected transition-metal elements. The dataset included entries with unspecified magnetic order. PASP standardized the structures to crystallographic primitive cells. We evaluated prescribed spin configurations at fixed atomic positions and lattice vectors using noncollinear DFT+$U$ with spin--orbit coupling in VASP. The calculations used the projector augmented-wave method\cite{blochl1994} and the Perdew--Burke--Ernzerhof functional\cite{perdew1996}. Element-dependent Hubbard corrections were applied to the $d$ orbitals of the designated magnetic elements. The constraints were applied to local spin directions, with moment magnitudes free to relax. We excluded entries for which every modeled element showed near-zero local moments in both the ferromagnetic reference and the other converged configurations (Sec.~S2 of the Supplemental Material). Further computational settings are given in Sec.~S1.

\subsection{Configuration selection and model fitting}

We constructed the symmetry-allowed interaction basis in Eq.~\eqref{eq:effective_hamiltonian} using an intersite cutoff of 15~bohr (7.94~\AA). Candidate spin configurations were generated in symmetry-inequivalent cells containing up to 64 atoms, with spin directions sampled along independently rotated local axes at each magnetic site. D-optimal sampling selected up to 20 configurations for DFT using an information matrix built from energy-difference and spin-force features.

For each spin configuration $c$, we defined $\Delta E_c$ as the DFT energy difference relative to the ferromagnetic reference in the same simulation cell, divided by the number of crystallographic primitive cells $N_c$ in that cell. We fitted the interaction coefficients jointly to these energy differences and to spin forces derived from the constraining fields and local moments.

For the set $\mathcal C$ of configurations used in fitting, we calculated the energy RMSE per atom from the differences between the model and DFT values of $\Delta E_c$ as
\begin{equation}\label{eq:rmse_energy}
\mathrm{RMSE}_{E}=\frac{1}{N_{\mathrm{at}}^{\mathrm{prim}}}
\sqrt{\frac{1}{|\mathcal C|}\sum_{c\in\mathcal C}
\left(\Delta E_c^{\mathrm{model}}-\Delta E_c^{\mathrm{DFT}}\right)^2},
\end{equation}
where $N_{\mathrm{at}}^{\mathrm{prim}}$ is the number of atoms in the crystallographic primitive cell. For the same configurations, we calculated the spin-force RMSE in meV over the Cartesian force components. Further details are given in Sec.~S1 of the Supplemental Material.

\subsection{Monte Carlo simulations}

We performed all Monte Carlo simulations in PASP using the fitted Hamiltonian. For magnetic-state searches, we generated symmetry-inequivalent supercells containing four, five, or six crystallographic primitive cells by derivative-structure enumeration\cite{hart2008}. We sampled spin configurations in each supercell by PTMC under periodic boundary conditions. Low-energy configurations were then relaxed in PASP at fixed crystal geometry. We compared the relaxed energies per crystallographic primitive cell and retained the lowest-energy configuration as the predicted magnetic structure.

We used larger magnetic supercells containing approximately 1,000 magnetic atoms to estimate ordering temperatures. The standard Monte Carlo temperature scan extended to 600~K. After equilibration, we evaluated the magnetic susceptibility, heat capacity, and magnetization moments. We estimated the ordering temperature from the peak position of the magnetic susceptibility.

\subsection{Magnetic symmetry and classification}

Before symmetry analysis, we set relaxed moment vectors with magnitudes below $10^{-4}$ in the stored units to zero. We tested for collinearity using the fraction of the total squared moment along the principal axis. For fractions of at least 0.985, PASP tested a projection onto that axis, allowing parallel and antiparallel orientations. PASP then determined the minimal magnetic cell from pure translations that preserved the atomic structure and the processed spins, using a spin-component tolerance of 0.02. We used this cell to identify the spin group and magnetic space group\cite{chen2024ssg,shinohara2023}.

Based on the moment orientations, net magnetization, and spin-group symmetry of the resulting magnetic structures, we classified the predicted states as noncollinear magnets, conventional antiferromagnets, ferromagnets, ferrimagnets, or altermagnets. Spin-group symmetry distinguishes altermagnetic order from conventional collinear antiferromagnetic order.

\begin{acknowledgments}
We acknowledge financial support from the National Key R\&D Program of China (Grant No.~2022YFA1402901), the National Natural Science Foundation of China (NSFC, Grant No.~12188101), the Shanghai Science and Technology Program (No.~23JC1400900), the Guangdong Major Project of Basic and Applied Basic Research (Future Functional Materials under Extreme Conditions, Grant No.~2021B0301030005), the Shanghai Pilot Program for Basic Research at Fudan University (No.~23TQ017), and the New Cornerstone Science Foundation. We also acknowledge support from the robotic AI-Scientist platform of the Chinese Academy of Sciences.
\end{acknowledgments}

\end{document}